\documentclass[11pt]{article}
\usepackage[preprint]{acl}
\usepackage{times}
\usepackage{latexsym}
\usepackage[T1]{fontenc}
\usepackage{microtype}
\usepackage{inconsolata}
\usepackage{float}
\usepackage{enumitem}
\usepackage[utf8]{inputenc} % added so raw UTF-8 characters (e.g. em-dashes) in the original text render correctly
\usepackage{graphicx} % DO NOT CHANGE THIS
\usepackage{caption} % DO NOT CHANGE THIS AND DO NOT ADD ANY OPTIONS TO IT
\usepackage{booktabs}
\usepackage{amsmath}
\usepackage{amssymb}
\usepackage{multirow}
\usepackage{xcolor} % Required for colors like teal, purple, orange
\usepackage{subcaption}
\usepackage{array}
\usepackage{dblfloatfix}
\usepackage{tabularx}
\usepackage{bm}
\usepackage{pgfplots}
\usepackage{pgfplotstable}
\usepgfplotslibrary{groupplots}
\pgfplotsset{compat=1.18}
\usepackage{makecell}
\usepackage{tikz}
\usetikzlibrary{
    arrows.meta,
    positioning,
    calc,
    fit,
    backgrounds,
    shapes.geometric
}

\title{Beyond Mel-Spectrograms: Continuous Codec Latents\\
as Acoustic Targets for Alignment-Free Flow-Matching TTS}

\author{
    \textbf{Gauri Tripathi, Akash Paswan, Adarsh Arigala, Srinivasan Umesh}
    \\[4pt]
    {\normalfont\fontsize{11}{13}\selectfont
    SPRING Lab, Indian Institute of Technology Madras, India}
    \\[4pt]
    {\normalfont\fontsize{10}{12}\selectfont
    gauritr19@gmail.com, akashpaswan.iitkgp@gmail.com}
    \\[1pt]
    {\normalfont\fontsize{10}{12}\selectfont
    arigalaadarsh780@gmail.com, umeshs@ee.iitm.ac.in}
}

\begin{document}
\raggedbottom
\maketitle

% ============================
%  ABSTRACT
%  ABSTRACT
\begin{abstract}
Mel-spectrograms are widely used as acoustic targets
for alignment-free flow-matching text-to-speech (TTS).
We explore continuous neural codec latents as an
alternative, demonstrating improvements in synthesis
quality and training convergence with AudioDec.
Within A-DMA, we replace mel-spectrogram targets with
continuous AudioDec latents and reconstruct speech
through a frozen codec decoder. On LibriSpeech-PC
test-clean, the AudioDec-based system achieves
1.74\% word error rate and 4.16 UTMOS, compared
with 2.24\% and 4.05 for the mel-based baseline.
A 23-listener study further supports improved
perceived speech quality, with MOS increasing
from 3.90 to 4.14. Under the adopted frame-based
batching configuration, the system reaches the
baseline's final word error rate in approximately
180k rather than 400k updates. Improvements in
intelligibility and predicted quality also extend
to noisy and bandwidth-degraded reference conditions.
Reconstruction studies across AudioDec, EnCodec,
and DAC, together with a learned DAC bottleneck
experiment, provide complementary analysis of
acoustic target selection. These results demonstrate
the potential of continuous AudioDec targets and
motivate acoustic target design as a practical
direction for improving alignment-free TTS.
\end{abstract}

% ============================
%  1. INTRODUCTION
% ============================

\section{Introduction}
\label{sec:intro}

Flow-matching models have advanced text-to-speech
(TTS) synthesis~\cite{le2024voicebox,chen2025f5tts}.
Alignment-free systems such as
E2 TTS~\cite{eskimez2024e2tts} and
F5-TTS~\cite{chen2025f5tts} generate speech without
explicit phoneme-duration modeling.
A-DMA~\cite{ye2025adma} extends F5-TTS through
dual-modality alignment. These systems commonly
predict mel-spectrograms, subsequently converted
to waveforms by neural vocoders. Their success
motivates examining acoustic target design alongside
generative architectures and training objectives.
Neural codecs learn compact waveform representations,
providing alternative acoustic targets. Examples include
AudioDec~\cite{wu2023audiodec},
EnCodec~\cite{defossez2022encodec}, and
DAC~\cite{kumar2023dac}. Codec representations also support
token-based speech generation, as demonstrated by
VALL-E~\cite{wang2023valle}.

VAE-based continuous-latent systems use representations
learned through a variational objective~\cite{kim2021vits,
chen2026textaudiobox}. Existing continuous-latent systems employ different
acoustic representations. NaturalSpeech~2 applies
latent diffusion to codec latent
vectors~\cite{shen2023naturalspeech2}. Our targets are instead the continuous
pre-quantization features of AudioDec, a pretrained waveform
codec~\cite{wu2023audiodec}. These features are extracted
deterministically and used without additional variational
training or target-space adaptation. The question is whether
a representation learned for waveform coding can also serve
as an effective acoustic target within alignment-free flow
matching space.

Within an alignment-free framework that requires no explicit
duration modeling or external phoneme alignment, replacing
mel targets with continuous AudioDec latents improves
intelligibility and perceptual quality over mel-based A-DMA,
with benefits extending to degraded reference conditions.
These gains are obtained with AudioDec latents as targets,
decoded by the codec's own frozen decoder, while the
generative framework is unchanged. Cross-codec reconstruction
and DAC bottleneck experiments further show that reconstruction
fidelity alone does not determine generative suitability:
target selection and transformation also matter for effective
TTS modeling.

Our contributions are:
\begin{itemize}[topsep=2pt,itemsep=2pt,parsep=0pt,partopsep=0pt]

\item We extend the F5-TTS-based A-DMA framework
with continuous pre-quantization AudioDec targets,
providing an empirical comparison with its
mel-based counterpart.

\item On LibriSpeech-PC test-clean, the AudioDec-based
system achieves 1.74\% WER and 4.16 UTMOS, compared
with 2.24\% and 4.05 for mel, alongside lower
embedding-based speaker similarity.

\item HiFi-GAN~\cite{hifigan} reconstruction studies
across AudioDec, EnCodec, and DAC, together with
a learned DAC bottleneck experiment, show that
reconstruction fidelity alone does not determine
generative suitability, highlighting the role
of acoustic target selection and transformation.

\item With reference prompts downsampled from
16 to 8~kHz, AudioDec improves intelligibility
and predicted perceptual quality over mel while
achieving comparable speaker similarity,
demonstrating its usefulness under limited
reference bandwidth.

\item Across MUSAN~\cite{snyder2015musan} and
WHAM!~\cite{wichern2019wham} reference corruption,
AudioDec achieves lower WER/CER and higher UTMOS
at every tested SNR, extending its synthesis
advantages to noisy reference conditions.

\end{itemize}
% ============================
%  METHODOLOGY
% ============================

\section{Methodology}
\label{sec:method}

\begin{figure*}[t]
\centering
\includegraphics[width=\textwidth]{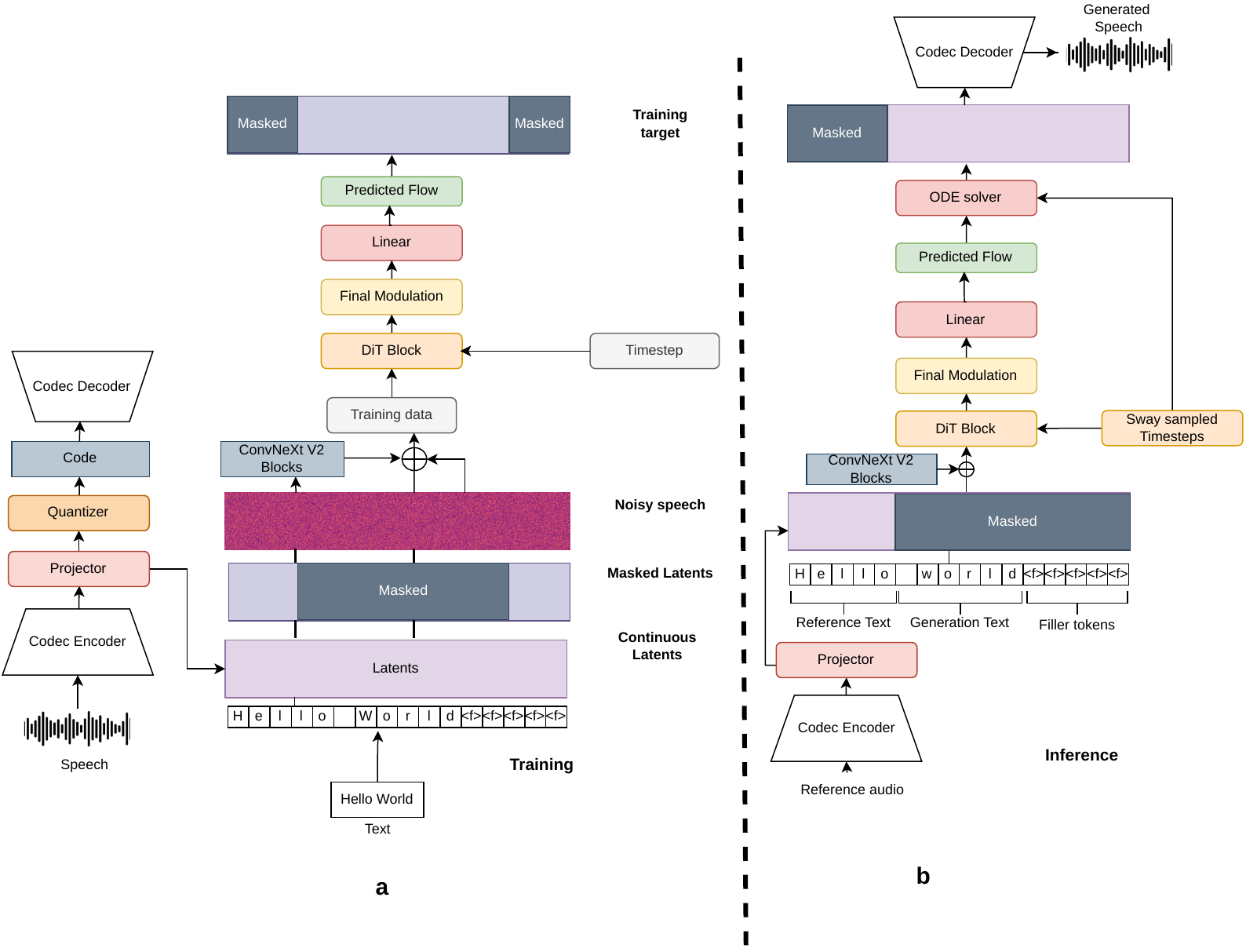}
\caption{Overview of the AudioDec-based TTS framework.
(a) Training: a frozen AudioDec encoder provides continuous
acoustic targets, and a text-conditioned A-DMA model learns
a conditional velocity field using masked acoustic
conditioning. (b) Inference: flow-matching generates
continuous latents conditioned on text and reference
speech, and the frozen AudioDec decoder reconstructs
the waveform.}
\label{fig:architecture}
\end{figure*}

\subsection{System Overview}
\label{sec:overview}

We investigate continuous AudioDec latents as acoustic
targets within the alignment-free A-DMA
framework~\cite{ye2025adma}.
As illustrated in Figure~\ref{fig:architecture}, a frozen
AudioDec encoder maps training speech to a continuous
latent sequence. Random masking provides acoustic
conditioning, and a Diffusion Transformer
(DiT)~\cite{peebles2023dit} learns a text-conditioned
velocity field using Conditional Flow Matching (CFM).
Following A-DMA, training also incorporates CTC-based
text alignment and self-supervised learning (SSL)
speech alignment objectives.

At inference, the learned velocity field transforms
Gaussian noise into acoustic latents conditioned on
the text and reference prompt. The frozen AudioDec
decoder converts the generated latents into speech.

\subsection{Conditional Flow Matching Framework}
\label{sec:cfm}

CFM~\cite{lipman2022flow,liu2022flow} trains a
time-dependent velocity field $v_\theta$ along a
probability path connecting Gaussian noise
$p_0=\mathcal{N}(0,I)$ to the target distribution $p_1$.
For a noise sample $x_0$ and an acoustic target $x_1$,
we use the linear interpolation
\begin{equation}
x_t=(1-t)x_0+tx_1,
\label{eq:xt}
\end{equation}
where $t\sim\mathcal{U}[0,1]$.

The corresponding training objective is
\begin{equation}
\mathcal{L}_{\mathrm{CFM}}
=
\mathbb{E}_{t,x_0,x_1}
\left[
\left\|
v_\theta(x_t,t,c)-(x_1-x_0)
\right\|^2
\right],
\label{eq:cfm}
\end{equation}
where $c$ denotes the text and acoustic conditioning.

During inference, we integrate the ordinary differential
equation~\cite{chen2018neuralode}
\begin{equation}
\dot{x}_t=v_\theta(x_t,t,c)
\label{eq:ode}
\end{equation}
from $t=0$ to $t=1$ to generate acoustic targets.

Following A-DMA, the complete training objective is
\begin{equation}
\begin{aligned}
\mathcal{L}_{\mathrm{total}}
&= \mathcal{L}_{\mathrm{CFM}}
+ \lambda_{\mathrm{text}}\mathcal{L}_{\mathrm{text}} \\
&\quad
+ \lambda_{\mathrm{speech}}\mathcal{L}_{\mathrm{speech}},
\end{aligned}
\label{eq:total}
\end{equation}
where $\mathcal{L}_{\mathrm{text}}$ is the CTC-based
text alignment objective and
$\mathcal{L}_{\mathrm{speech}}$ aligns speech
representations with SSL features computed from the
first 21 layers of HuBERT~\cite{hsu2021hubert}.
We retain the A-DMA loss weights:
$\lambda_{\mathrm{text}}=0.1$ and
$\lambda_{\mathrm{speech}}=1.0$.

\subsection{Continuous AudioDec Targets}
\label{sec:audiodec_system}

A standard neural codec maps a waveform $s$ through an
encoder $E$, residual vector quantization (RVQ), and
a decoder $D$:
\begin{equation}
s \xrightarrow{E} z
\xrightarrow{\mathrm{RVQ}} \hat{z}
\xrightarrow{D} \hat{s}.
\end{equation}

We bypass RVQ and use the continuous encoder output
of the pretrained AudioDec 24~kHz symmetric
autoencoder~\cite{wu2023audiodec}:
\begin{equation}
x_1=z=E(s)\in\mathbb{R}^{T'\times64}.
\end{equation}
Both the encoder and decoder remain frozen during
TTS training. An encoder stride of 300 samples at
24~kHz yields 80 latent frames per second.

The flow-matching model predicts targets in this
continuous space. At inference, the generated latent
sequence $\tilde{z}$ is decoded as
\begin{equation}
\tilde{s}=D(\tilde{z}).
\end{equation}
Thus, waveform synthesis uses the pretrained AudioDec
decoder paired with the target encoder.

\subsection{Model Architecture}
\label{sec:architecture}

Both systems use the DiT-Small backbone from A-DMA,
with model dimension 768, depth 18, 12 attention heads,
and a feed-forward multiplier of 2. Text refinement
uses four ConvNeXt V2~\cite{woo2023convnextv2} blocks
with kernel size 31.

The input and output projections accommodate
100-dimensional mel targets or 64-dimensional
AudioDec targets.

% ============================
%  EXPERIMENTAL SETUP
% ============================
\begin{table}[!ht]
\small
\centering
\caption{Shared backbone and optimization settings,
with representation-specific acoustic targets
and waveform decoders.}
\label{tab:hypers}
\setlength{\tabcolsep}{2pt}
\renewcommand{\arraystretch}{1.2}
\begin{tabular}{lcc}
\hline
\textbf{Parameter} &
\textbf{\makecell{Mel\\Baseline}} &
\textbf{\makecell{AudioDec\\Targets}} \\
\hline
Backbone                  & DiT-Small & DiT-Small \\
Acoustic target dim.      & 100 & 64 \\
Sampling rate             & 24~kHz & 24~kHz \\
Target frame rate         & 93.75 fps & 80 fps \\
Precision & BFloat16 & BFloat16 \\
Learning rate             & $7.5\times10^{-5}$ & $7.5\times10^{-5}$ \\
SSL feature dim.          & 1024 & 1024 \\
Warm-up updates           & 20{,}000 & 20{,}000 \\
Batching policy           & Dynamic & Dynamic \\
Estimated frame budget/GPU & 32{,}000 & 32{,}000 \\
Nominal audio capacity/GPU & 341.3 s & 400 s \\
Waveform decoder          & Vocos & AudioDec \\
\hline
\end{tabular}
\end{table}
\begin{table*}[t]
\centering
\begin{tabular}{c cccc cccc}
\toprule
\multirow{2}{*}{\makecell{Updates \\ (K)}}
& \multicolumn{4}{c}{Mel-Spectrogram}
& \multicolumn{4}{c}{AudioDec Latents} \\

\cmidrule(lr){2-5}
\cmidrule(lr){6-9}

& WER$\bm{\downarrow}$ & SIM$\bm{\uparrow}$ & UTMOS$\bm{\uparrow}$ & CER$\bm{\downarrow}$
& WER$\bm{\downarrow}$ & SIM$\bm{\uparrow}$ & UTMOS$\bm{\uparrow}$ & CER$\bm{\downarrow}$ \\

\midrule

Ground Truth  
& 2.47 & \textbf{0.695} & 4.098 & 0.93 
& 2.47 & \textbf{0.695} & 4.098 & 0.93 \\

\midrule

100 
& 10.24 & 0.533 & 3.865 & 6.79 
& 3.37 & 0.5413 & 4.19 & 1.58 \\

200
& 3.14 & 0.575 & 3.99 & 1.55 
& 2.11 & 0.5462 & 4.06 & 0.804 \\

300 
& 2.53 & 0.591 & 4.061 & 1.16 
& 1.92 & 0.5563 & 4.14 & 0.7760 \\

400
& 2.24 & 0.603 & 4.052 & 0.87 
& \textbf{1.74} & 0.5638 & \textbf{4.16} & \textbf{0.543} \\

\bottomrule
\end{tabular}
\caption{Performance of the mel-based and
AudioDec-based systems at 100k-update intervals
on LibriSpeech-PC test-clean using cross-sentence
generation.}
\label{tab:main_results}
\end{table*}
\section{Experimental Setup}
\label{sec:setup}
\subsection{Training Data and Hyperparameters}
\label{sec:training}
Both systems are trained on LibriTTS~\cite{zen2019libritts},
comprising approximately 585 hours of multi-speaker
English speech. They share the DiT-Small backbone,
training objectives, optimization settings, and
dynamic batching procedure. Acoustic target
dimensionality, frame rate, and waveform decoder
differ, as summarized in Table~\ref{tab:hypers}.
During synthesis, the mel baseline reconstructs
waveforms using Vocos~\cite{siuzdak2023vocos},
while the AudioDec-based system uses the frozen
codec decoder.

\noindent\paragraph{Batching and training comparisons.}
Both systems follow the same dynamic batching policy,
with up to 32{,}000 estimated frames per GPU and
64 utterances per batch. Equal frame limits correspond
to different speech durations: approximately
341.3 seconds for mel and 400 seconds for AudioDec
when fully used. We interpret training progress
in relation to both update count and these nominal
speech-duration equivalents.
\subsection{Evaluation}
\label{sec:eval}
Following A-DMA, we evaluate on the
LibriSpeech-PC~\cite{meister2023librispeechpc}
test-clean benchmark, derived from
LibriSpeech~\cite{panayotov2015librispeech},
using a cross-sentence generation protocol, where one utterance from a speaker provides the reference speech prompt and another provides the target text for synthesis. Model performance is measured using Word Error Rate (WER) and Character Error Rate (CER) computed with Faster-Whisper (\texttt{large-v3}, beam size 5)~\cite{radford2022whisper} to assess intelligibility. Speaker similarity (SIM) is computed as the cosine
similarity between generated- and reference-speech
embeddings, using an ECAPA-TDNN
encoder~\cite{desplanques2020ecapa} with
WavLM-large features~\cite{Chen2021WavLM}, and perceptual quality using the UTMOS (\texttt{utmos22\_strong}) predictor~\cite{saeki2022utmos}. Lower WER/CER and higher SIM/UTMOS indicate better performance.

% ============================
%  6. RESULTS
% ============================
\section{Results}
\label{sec:results}

\subsection{Main Results}
\label{subsec}

Table~\ref{tab:main_results} summarizes the results on
LibriSpeech-PC test-clean. The AudioDec-based system
achieves a WER of 1.74\% and a CER of 0.54\%, compared
with 2.24\% and 0.87\% for the mel-based baseline,
corresponding to relative reductions of 22.3\% and
37.9\%, respectively. UTMOS increases from 4.05 to 4.16,
indicating higher predicted perceptual quality.
Speaker similarity decreases from 0.603 to 0.564.
These results demonstrate improved intelligibility
and predicted quality alongside a trade-off in
embedding-based speaker similarity.

\begin{figure}[!ht]
\centering
\captionsetup{skip=3pt}
\begin{tikzpicture}

\begin{axis}[
  name=mainax,
  width=0.92\columnwidth,
  height=6.5cm,
  font=\small,
  xlabel={Steps (k)},
  ylabel={\textcolor{blue!70!black}{WER (\%)}},
  ylabel style={text=blue!70!black},
  yticklabel style={text=blue!70!black},
  ytick style={color=blue!70!black},
  xmin=20,xmax=420,
  ymin=0,ymax=40,
  xtick={40,60,80,100,120,140,160,180,200,220,240,260,280,300,320,340,360,380,400},
  xticklabel style={font=\scriptsize,rotate=45,anchor=east},
  axis y line*=left,
  axis x line=bottom,
  grid=major,
  grid style={dotted,gray!35},
  legend style={
      at={(0.97,0.97)},
      anchor=north east,
      draw=black!30,
      fill=white,
      font=\small
  }
]

\addplot[
    color=blue!80!black,
    very thick,
    mark=*,
    mark size=1.8pt
]
coordinates{
(40,23.43)
(60,10.04)
(80,4.93)
(100,3.37)
(120,2.59)
(140,2.37)
(160,2.27)
(180,2.04)
(200,2.11)
(220,2.05)
(240,2.42)
(260,2.07)
(280,2.11)
(300,1.92)
(320,2.02)
(340,1.83)
(360,1.88)
(380,2.04)
(400,1.74)
};

\addlegendentry{AudioDec TTS (WER)}
\addplot[
    color=cyan!70!black,
    very thick,
    dashed,
    mark=square*,
    mark size=1.8pt
]
coordinates{
(40,37.45)
(60,21.95)
(80,14.78)
(100,10.24)
(120,7.43)
(140,5.63)
(160,4.68)
(180,3.76)
(200,3.14)
(220,2.99)
(240,2.84)
(260,2.77)
(280,2.51)
(300,2.53)
(320,2.51)
(340,2.51)
(360,2.50)
(380,2.14)
(400,2.24)
};

\addlegendentry{Mel-spec TTS (WER)}

\end{axis}

\begin{axis}[
  at={(mainax.south east)},
  anchor=south east,
  width=0.92\columnwidth,
  height=6.5cm,
  font=\small,
ylabel={\textcolor{green!50!black}{UTMOS}},
ylabel style={text=green!50!black,xshift=-8pt},
yticklabel style={font=\scriptsize,text=green!50!black,xshift=-2pt},
  ytick style={color=green!50!black},
  xmin=20,xmax=420,
  ymin=3.4,ymax=4.4,
  xtick={40,60,80,100,120,140,160,180,200,220,240,260,280,300,320,340,360,380,400},
  axis y line*=right,
  axis x line=none,
  legend style={
      at={(0.97,0.55)},
      anchor=north east,
      draw=black!30,
      fill=white,
      font=\small
  }
]

\addplot[
    color=green!70!black,
    very thick,
    mark=*,
    mark size=1.8pt
]
coordinates{
(40,3.6698)
(60,4.0651)
(80,4.1636)
(100,4.1919)
(120,4.2016)
(140,4.1937)
(160,4.1724)
(180,4.1425)
(200,4.0622)
(220,4.1071)
(240,4.1133)
(260,4.1351)
(280,4.1417)
(300,4.1628)
(320,4.1260)
(340,4.1424)
(360,4.1443)
(380,4.1477)
(400,4.1600)
};

\addlegendentry{AudioDec TTS (UTMOS)}
\addplot[
    color=orange!85!black,
    very thick,
    dashed,
    mark=square*,
    mark size=1.8pt
]
coordinates{
(40,2.927)
(60,3.507)
(80,3.748)
(100,3.865)
(120,3.945)
(140,3.971)
(160,3.973)
(180,3.999)
(200,3.999)
(220,4.015)
(240,4.020)
(260,4.028)
(280,4.041)
(300,4.061)
(320,4.050)
(340,4.044)
(360,4.063)
(380,4.069)
(400,4.052)
};

\addlegendentry{Mel-spec TTS (UTMOS)}

\end{axis}

\end{tikzpicture}

\caption{WER and UTMOS across training updates
on LibriSpeech-PC test-clean using cross-sentence
generation.}
\label{fig:convergence}
\end{figure}
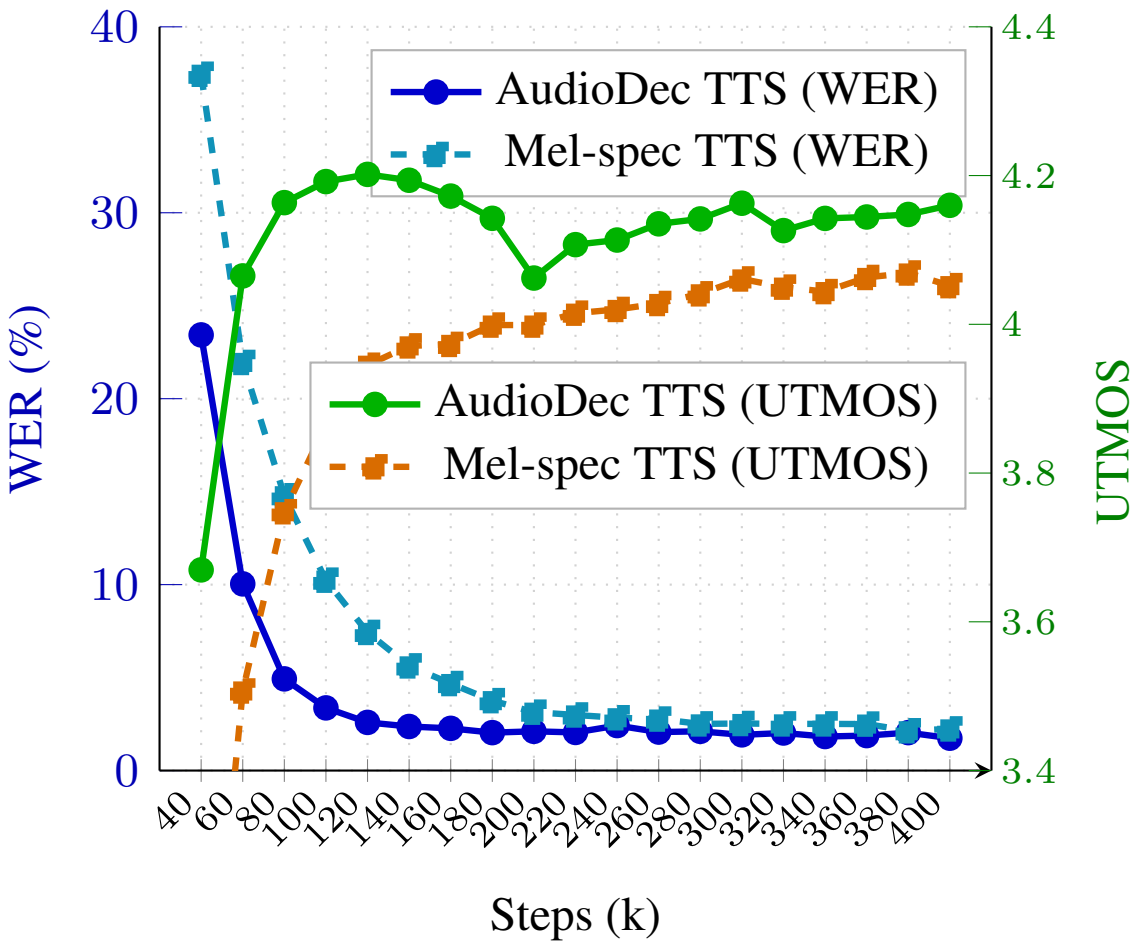

Figure~\ref{fig:convergence} shows the training
trajectories evaluated at 20k-update intervals.
At 100k updates, the AudioDec-based system achieves
a WER of 3.37\% and a CER of 1.58\%, compared with
10.24\% and 6.79\% for the mel-based baseline.
It reaches a WER comparable to the baseline's final
result of approximately 2.2\% by approximately
180k updates, versus 400k updates for the baseline.

These trajectories show faster improvement per update
for the AudioDec-based system under the adopted
frame-based batching configuration. As discussed in
Section~\ref{sec:training}, the target frame rates
yield different nominal audio durations per batch.

\paragraph{Subjective Evaluation.}
We conducted a MOS study with 23 listeners rating
10 audio samples per system from LibriSpeech-PC
on a scale of 1 to 5. AudioDec achieved a higher
MOS than mel (4.14 versus 3.90;
Table~\ref{tab:mos}), with a statistically significant
difference in a two-sided paired t-test across
listener means ($t(22)=2.23$, $p=0.036$). Listeners noted better word clarity, improved naturalness, and a more pleasant listening
experience with AudioDec outputs.

\begin{table}[t]
\centering
\small
\begin{tabular}{lc}
\toprule
System & MOS$\uparrow$ \\
\midrule
Mel-Spec & $3.90 \pm 0.29$ \\
AudioDec & $4.14 \pm 0.35$ \\
\bottomrule
\end{tabular}
\caption{Speech-quality MOS with 95\% confidence
intervals computed across listener means.}
\label{tab:mos}
\end{table}
% ============================
%  7. ANALYSIS
% ============================

\section{Analysis}
\label{sec:analysis}
\subsection{Why Do Continuous Codec Latents Work Well for Flow-Matching TTS?}
\label{sec:why_fast}

The experimental results suggest that continuous AudioDec latents provide a substantially more effective target space for flow-matching TTS than conventional mel-spectrograms. In particular, the proposed approach converges significantly faster during training while achieving higher final perceptual quality. We hypothesize several complementary factors contributing to this behavior.

\textbf{(1) A more learnable generative target space.}
Flow matching learns to transform noise into acoustic
targets, making their learnability important alongside
reconstruction fidelity. The convergence trends in
Figure~\ref{fig:convergence} suggest that AudioDec
latents provide a more learnable target space within
the tested A-DMA configuration: the system achieves
lower WER/CER at intermediate checkpoints and reaches
comparable intelligibility in fewer updates under
the adopted frame-based batching scheme.

\textbf{(2) A more compact acoustic target.}
AudioDec uses 64-dimensional targets at 80 fps,
compared with 100-dimensional mel targets at
93.75 fps, yielding 14.7\% fewer frames and
45.4\% fewer target values for equal speech duration.
This compactness may simplify acoustic prediction.
The improved synthesis obtained with a learned DAC
bottleneck (Section~\ref{sec:higherdimension_ablation})
provides complementary evidence that target-space
structure matters for effective modeling.

\textbf{(3) Reconstruction quality and generation suitability.}
AudioDec provides waveform-trained
targets~\cite{wu2023audiodec} reconstructed through
its pretrained decoder. Our cross-codec studies
(Section~\ref{sec:vocoder_ablation}) show stronger
reconstruction for EnCodec and DAC, but poor direct
TTS generation with high-dimensional DAC targets.
A learned DAC bottleneck improves synthesis,
indicating that reconstruction quality alone does
not determine suitability for generative modeling.

\subsection{Speaker Similarity}
\label{sec:sim_tradeoff}

AudioDec achieves lower speaker similarity than the
mel baseline despite improving intelligibility and
perceptual quality. A similar pattern appears in our
reconstruction study, where AudioDec yields lower
SIM than mel, EnCodec, and DAC. This suggests that
representation and waveform reconstruction may
partly contribute to the speaker-similarity trade-off.

However, stronger reconstruction does not necessarily
translate into better TTS generation. DAC achieves
higher reconstruction scores but performs poorly
when its original latents are modeled directly;
a learned bottleneck improves synthesis. These
findings highlight the distinction between
reconstruction fidelity and generative suitability,
examined further in
Sections~\ref{sec:vocoder_ablation}
and~\ref{sec:higherdimension_ablation}.

\begin{table*}[t]
\centering
\small
\setlength{\tabcolsep}{8pt}
\renewcommand{\arraystretch}{1.1}

\begin{tabular}{lcccc}
\toprule
\textbf{Representation} &
\textbf{WER}$\downarrow$ &
\textbf{CER}$\downarrow$ &
\textbf{SIM}$\uparrow$ &
\textbf{UTMOS}$\uparrow$ \\
\midrule

Mel-Spectrogram  & 2.985 & 1.130 & 0.658 & 2.156 \\
AudioDec Latents & 2.617 & 0.945 & 0.6245 & 3.042 \\
EnCodec Latents  & 2.469 & 0.864 & 0.6706 & 3.322 \\
DAC Latents      & \textbf{2.398} & \textbf{0.826} & \textbf{0.6845} & \textbf{3.397} \\

\bottomrule
\end{tabular}
\caption{
Comparison of acoustic representations using independently trained HiFi-GAN vocoders. Each vocoder was trained from scratch on LibriTTS using its corresponding representation, and reconstruction quality was evaluated on the LibriSpeech test-clean set to enable a fair comparison across representations.
}
\label{tab:reconstruction_main}
\end{table*}

\begin{table}[h]
\centering
\small
\setlength{\tabcolsep}{6pt}
\renewcommand{\arraystretch}{1.1}

\begin{tabular}{lcc}
\toprule
\textbf{Representation} &
\textbf{Test-Clean}$\uparrow$ &
\textbf{Test-Other}$\uparrow$ \\
\midrule

Ground Truth      & \textbf{4.056} & \textbf{3.483} \\
Mel-Spectrogram   & 3.588 & 3.062 \\
AudioDec Latents  & 3.560 & 3.042 \\
EnCodec Latents   & 3.746 & 3.197 \\
DAC Latents       & \textbf{3.765} & \textbf{3.198} \\

\bottomrule
\end{tabular}
\caption{
Comparison of HiFi-GAN vocoders trained using different codec representations. Results are reported as UTMOS scores on the LibriTTS test-clean and test-other subsets, where higher values indicate better perceptual speech quality.
}
\label{tab:utmos_libritts}

\end{table}
% ============================
%  8. ABLATION AND ROBUSTNESS STUDIES
% ============================
\section{Ablation Studies}
\label{sec:ablation}
\subsection{Information Preservation Through Vocoder Reconstruction}
\label{sec:vocoder_ablation}

To isolate the effect of the representation from that of native decoder
architectures, we conducted a controlled neural vocoder ablation. We
adapted the HiFi-GAN~\cite{hifigan} architecture to reconstruct
waveforms directly from continuous codec latents, replacing conventional
mel-spectrogram conditioning. The architecture employs transposed
convolutional upsampling with Multi-Receptive Field (MRF) residual
blocks and is optimized using the standard LSGAN objective with
Multi-Period and Multi-Scale discriminators, feature-matching loss, and
mel-spectrogram reconstruction loss. Identical vocoders were trained
\emph{from scratch} on the LibriTTS training set for each representation
(Mel, AudioDec, EnCodec, and DAC) and evaluated on LibriSpeech test-clean
(Table~\ref{tab:reconstruction_main}) and on the in-domain LibriTTS
test-clean and test-other sets (Table~\ref{tab:utmos_libritts}).

EnCodec and DAC give the strongest reconstruction on every reported
metric and evaluation set, with DAC highest. AudioDec and mel are closer
to each other, and their order depends on the evaluation set. On
LibriSpeech, AudioDec scores better than mel in WER, CER, and UTMOS but
has lower SIM (0.6245 vs.\ 0.658), the lowest of the four
representations. On the in-domain LibriTTS sets, which match the
vocoder training distribution, its UTMOS is slightly below mel (3.560
vs.\ 3.588 on test-clean). These vocoders involve no TTS model, so they
measure how much of the waveform each representation preserves, not how
readily it can be generated. The ordering here serves as a reference for
the TTS experiments: the lower reconstruction SIM of AudioDec anticipates
the speaker-similarity gap discussed in Section~\ref{sec:sim_tradeoff},
and whether reconstruction quality carries over to generation is examined
in Section~\ref{sec:higherdimension_ablation} and
Section~\ref{sec:analysis}.

This naturally raises the question: \textit{if DAC and
EnCodec achieve stronger reconstruction quality, why
was AudioDec selected for the full TTS system?}
The answer lies in the trade-off between reconstruction
fidelity and generative learnability. Higher-dimensional
latent spaces offer greater representational capacity,
but this capacity does not necessarily translate into
better generation. In our experiments, directly modeling
the original 1024-dimensional DAC latents resulted in
poor synthesis quality (UTMOS 1.58), while improving
generation required an additional bottleneck autoencoder,
increasing architectural complexity
(Section~\ref{sec:higherdimension_ablation}).
AudioDec's compact 64-dimensional latent space provides
a favorable balance between reconstruction quality and
generative learnability within the tested A-DMA
configuration, achieving improved intelligibility and
predicted perceptual quality without additional
target-space adaptation. These results suggest that
the optimal representation for waveform reconstruction
is not necessarily the optimal one for generative
speech synthesis.

\subsection{Challenges in Modeling Higher-Dimensional Codec Representations}
\label{sec:higherdimension_ablation}

To examine how latent dimensionality affects flow-matching optimization, we trained the model directly on the original 1024-dimensional DAC latents. Despite rapidly learning linguistic alignment (WER: 76.7\% $\rightarrow$ 7--8\%, CER $\approx$ 4\%), synthesis quality remained poor, with SIM reaching only 0.25 and UTMOS saturating at 1.58. This indicates that successful phonetic alignment alone is insufficient for high-quality speech generation and suggests that directly modeling very high-dimensional continuous latent spaces is considerably more difficult for flow matching.

\begin{figure}[ht]
    \centering
    \includegraphics[width=\columnwidth]{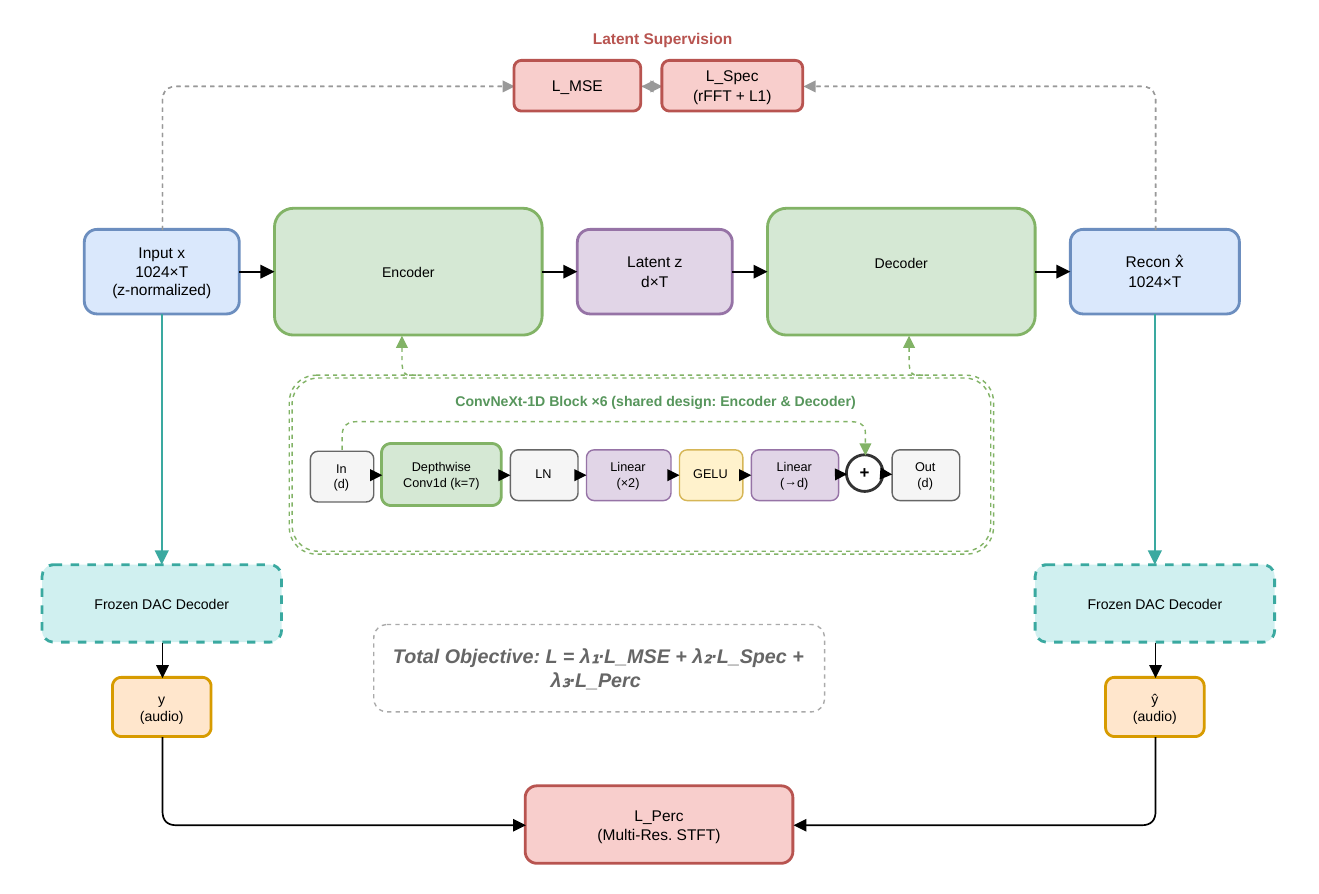}
    \caption{Architecture and training pipeline of the used bottleneck autoencoder.}
    \label{fig:bottleneck_ae}
\end{figure}

To determine whether this degradation was caused by excessive latent dimensionality rather than the representation itself, we introduced the bottleneck autoencoder shown in Figure~\ref{fig:bottleneck_ae}. The temporal ConvNeXt encoder compresses the 1024-dimensional DAC latents into a 256-dimensional representation and is trained using an audio-domain perceptual loss through a frozen DAC decoder. This substantially improved optimization, increasing performance to 2.26\% WER, 0.88\% CER, 0.528 SIM, and 3.54 UTMOS after 300k training steps.
Although dimensionality reduction makes DAC latents viable for TTS, the compressed representation still underperforms the native 64-dimensional AudioDec latents while requiring an additional compression and decoding stage. These results suggest that increasing representational capacity alone does not translate into better generative performance. Instead, compact latent spaces provide a more favorable balance between reconstruction fidelity, optimization stability, and inference efficiency for flow-matching-based speech synthesis.

\subsection{Bandwidth-Degraded Reference Speech}
\label{sec:bandwidth_ablation}

\begin{figure}[t]
\centering
\includegraphics[width=\columnwidth]
{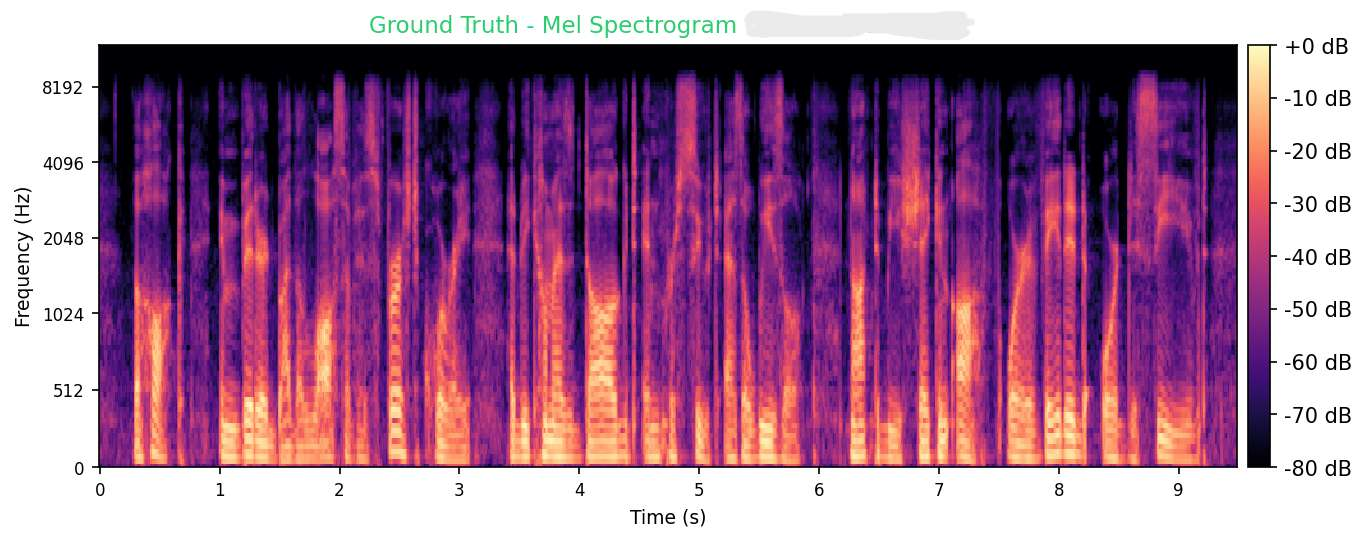}
\smallskip
\includegraphics[width=\columnwidth]
{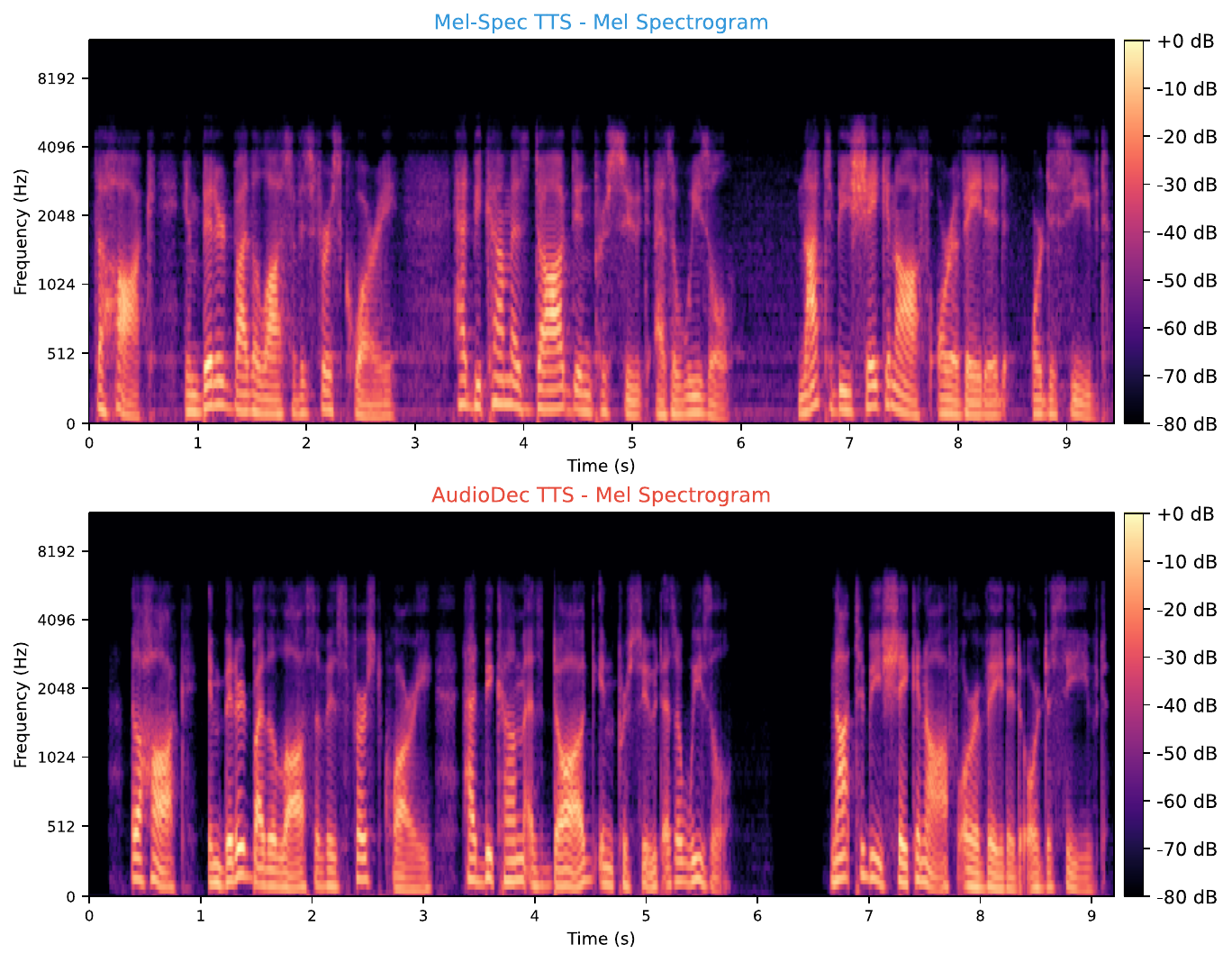}
\caption{Mel-spectrograms of clean ground-truth speech
(top), mel-based synthesis (middle), and AudioDec-based
synthesis (bottom). Both systems use identical reference
prompts downsampled from 16 to 8~kHz. The AudioDec output
exhibits greater high-frequency spectral energy than
the mel-based output.}
\label{fig:melspec}
\end{figure}

We examine whether the benefits of AudioDec-based
synthesis extend to reference speech with missing
high-frequency information. Original 16~kHz prompts
are downsampled to 8~kHz using anti-alias filtering
and polyphase resampling. Both systems receive
identical degraded prompts and target texts.
In Table~\ref{tab:bandwidth}, GT (8~kHz) reports
metrics for the degraded recordings, whose UTMOS
of 3.8076 reflects their restricted bandwidth;
system rows evaluate synthesized speech.

Under bandwidth-degraded conditioning, AudioDec's
advantage over mel widens: the relative WER reduction
increases from 22.3\% to 30.2\%, and the UTMOS gap
increases from 0.11 to 0.47. AudioDec achieves
4.06 UTMOS compared with 3.59 for mel, alongside
a 50.7\% reduction in CER. The speaker-similarity
deficit observed under clean conditioning also
disappears (0.4795 versus 0.4790): both systems
show lower SIM, but the decrease is smaller for
AudioDec. These results suggest that the
AudioDec-based system better maintains synthesis
quality when reference bandwidth is restricted.

Figure~\ref{fig:melspec} complements the quantitative
results: the AudioDec output exhibits stronger
high-frequency energy, illustrating broader-band
generation from a restricted-bandwidth prompt.
Together, these findings support AudioDec as a useful
acoustic target for reference-conditioned TTS when
full-band speech prompts are unavailable.

\begin{table}[t]
\centering
\footnotesize
\setlength{\tabcolsep}{3pt}

\begin{tabular}{lcccc}
\toprule
Method & WER (\%)$\downarrow$ & CER (\%)$\downarrow$
& SIM$\uparrow$ & UTMOS$\uparrow$ \\
\midrule
GT (8~kHz) & 2.527 & 0.915 & 0.6097 & 3.8076 \\
AudioDec   & 2.119 & 0.734 & 0.4795 & 4.058 \\
Mel-Spec   & 3.035 & 1.489 & 0.4790 & 3.5909 \\
\bottomrule
\end{tabular}

\caption{Results on LibriSpeech test-clean with
8~kHz reference prompts. GT (8~kHz) denotes degraded
recordings; system rows report synthesized speech.}
\label{tab:bandwidth}
\end{table}

\begin{table*}[t]
\centering
\footnotesize
\setlength{\tabcolsep}{3pt}
\resizebox{\textwidth}{!}{%
\begin{tabular}{lcccc|cccc|cccc}
\toprule
\multirow{2}{*}{Noise Level} &
\multicolumn{4}{c|}{Ground Truth} &
\multicolumn{4}{c|}{AudioDec (400k)} &
\multicolumn{4}{c}{Mel-Spectrogram TTS} \\
\cmidrule(lr){2-5}
\cmidrule(lr){6-9}
\cmidrule(lr){10-13}

& WER$\downarrow$ & CER$\downarrow$ & SIM$\uparrow$ & UTMOS$\uparrow$
& WER$\downarrow$ & CER$\downarrow$ & SIM$\uparrow$ & UTMOS$\uparrow$
& WER$\downarrow$ & CER$\downarrow$ & SIM$\uparrow$ & UTMOS$\uparrow$ \\
\midrule

20 dB & 2.311 & 0.748 & 0.6783 & 3.4295
      & 1.878 & 0.659 & 0.5254 & 3.936
      & 2.158 & 0.821 & 0.5715 & 3.8531 \\

15 dB & 2.497 & 0.880 & 0.6691 & 3.0574
      & 2.012 & 0.790 & 0.5027 & 3.7954
      & 2.497 & 1.041 & 0.5472 & 3.7167 \\

10 dB & 2.580 & 0.899 & 0.6546 & 2.4884
      & 2.066 & 0.777 & 0.4679 & 3.573
      & 2.539 & 1.170 & 0.5097 & 3.4686 \\

5 dB  & 3.097 & 1.257 & 0.6269 & 2.0379
      & 2.070 & 0.754 & 0.4175 & 3.754
      & 2.816 & 1.356 & 0.4573 & 3.1708 \\

0 dB  & 4.420 & 2.315 & 0.5925 & 1.7346
      & 2.484 & 1.030 & 0.3681 & 3.1245
      & 3.194 & 1.651 & 0.3981 & 2.9335 \\

\bottomrule
\end{tabular}
}
\caption{Robustness evaluation under additive MUSAN noise at varying SNR levels.}
\label{tab:musan_noise}
\end{table*}

\begin{table*}[t]
\centering
\footnotesize
\setlength{\tabcolsep}{3pt}
\resizebox{\textwidth}{!}{%
\begin{tabular}{lcccc|cccc|cccc}
\toprule
\multirow{2}{*}{Noise Level} &
\multicolumn{4}{c|}{Ground Truth} &
\multicolumn{4}{c|}{AudioDec (400k)} &
\multicolumn{4}{c}{Mel-Spectrogram TTS} \\
\cmidrule(lr){2-5}
\cmidrule(lr){6-9}
\cmidrule(lr){10-13}

& WER$\downarrow$ & CER$\downarrow$ & SIM$\uparrow$ & UTMOS$\uparrow$
& WER$\downarrow$ & CER$\downarrow$ & SIM$\uparrow$ & UTMOS$\uparrow$
& WER$\downarrow$ & CER$\downarrow$ & SIM$\uparrow$ & UTMOS$\uparrow$ \\
\midrule

20 dB & 2.399 & 0.849 & 0.6773 & 3.1977
      & 1.924 & 0.649 & 0.5060 & 3.5831
      & 2.460 & 1.110 & 0.5496 & 3.5536 \\

15 dB & 2.823 & 1.129 & 0.6485 & 1.9025
      & 1.947 & 0.742 & 0.5045 & 3.5073
      & 2.583 & 1.180 & 0.4514 & 2.5939 \\

10 dB & 3.035 & 1.371 & 0.6134 & 1.7326
      & 2.280 & 0.952 & 0.34597 & 2.1778
      & 2.911 & 1.420 & 0.32701 & 2.0709 \\

5 dB & 3.204 & 1.844 & 0.6120 & 1.5792
     & 2.501 & 1.073 & 0.2449 & 2.0285
     & 3.943 & 2.180 & 0.21047 & 1.9053 \\

0 dB & 4.829 & 2.495 & 0.6004 & 1.4024
     & 2.592 & 1.159 & 0.2964 & 1.997
     & 3.964 & 2.400 & 0.2007 & 1.843 \\

\bottomrule
\end{tabular}
}
\caption{Robustness evaluation under additive WHAM! noise at varying SNR levels.}
\label{tab:wham_noise}
\end{table*}

\subsection{Robustness to Noise}
\label{sec:noise_robustness}

We evaluate synthesis with reference prompts corrupted
by MUSAN~\cite{snyder2015musan} and
WHAM!~\cite{wichern2019wham} noise at 20--0~dB SNR.
Noise recordings are resampled, length-matched, and
scaled before mixing and normalization. Corruption
is applied only at inference; both systems are trained
on clean speech and receive identical noisy prompts
and target texts. GT denotes corrupted recordings,
while system rows report synthesized-speech metrics.

Tables~\ref{tab:musan_noise} and~\ref{tab:wham_noise}
show lower WER/CER and higher UTMOS for AudioDec
across all tested SNRs. At 0~dB, relative WER
reductions reach 22.2\% for MUSAN and 34.6\% for
WHAM!, compared with 13.0\% and 21.8\% at 20~dB.
UTMOS improves from 2.93 to 3.12 under MUSAN
and from 1.84 to 2.00 under WHAM! at 0~dB.

Under WHAM! corruption, AudioDec also achieves higher
speaker similarity at 15, 10, 5, and 0~dB SNR,
reaching 0.2964 versus 0.2007 for mel at 0~dB.
Together with the bandwidth results, these findings
support continuous AudioDec targets for synthesis
under degraded reference conditioning, with consistent
intelligibility and predicted-quality advantages
within the tested A-DMA configuration.

% ============================
%  9. FUTURE WORK
% ============================
\section{Limitations}
\label{sec:Limitations}

This study examines continuous codec targets in a controlled setting:
a single DiT-Small backbone trained on English LibriTTS (585 hours),
with TTS experiments on AudioDec and an in-house mel-based A-DMA
baseline. Whether the findings extend to larger models, additional
codecs, multilingual speech, and other generative frameworks remains to
be tested.

% ============================
%  10. CONCLUSION
% ============================
\section{Conclusion}
\label{sec:conclusion}
We examined acoustic target design for alignment-free
flow-matching TTS by replacing mel-spectrograms in
A-DMA with continuous latents from a frozen AudioDec
codec. The resulting system improves intelligibility
and perceptual quality, supported by objective metrics
and listener evaluation, alongside a speaker-similarity
trade-off. These benefits extend to noisy and
bandwidth-limited reference speech, with stronger
intermediate performance under the adopted frame-based
batching configuration. Cross-codec reconstruction
and DAC bottleneck experiments show that reconstruction
fidelity alone does not ensure effective generation,
while target-space transformation can substantially
improve synthesis. Together, these findings establish
AudioDec as an effective alternative within A-DMA
and highlight acoustic target design as a practical
direction for advancing generative TTS.

\section*{Potential Risks}
Reference-conditioned TTS may enable impersonation
or unauthorized voice cloning. Applications should
obtain speaker consent and identify synthesized speech.

\section*{Future Work}
Future work will explore additional cross-codec targets,
multilingual synthesis, and human evaluation of
speaker similarity.

\section*{Generative AI Usage}
Generative AI tools assisted with manuscript revision,
language editing, and literature checks. The authors
retain responsibility for the final content,
citations, and experimental results.
 
% ============================
%  REFERENCES
% ============================

%\bibliographystyle{acl_natbib}
\bibliography{custom}

\end{document}